\documentclass[
]{ceurart}

\usepackage{listings}
\usepackage{microtype}
\usepackage{url}

\begin{document}

%%
%% Rights management information.
%% CC-BY is default license.
\copyrightyear{2022}
\copyrightclause{Copyright for this paper by its authors.
  Use permitted under Creative Commons License Attribution 4.0
  International (CC BY 4.0).}

%%
%% This command is for the conference information
\conference{ICSOB ’26: 17th International Conference on Software Business, October 26–28, 2026, Gothenburg, Sweden}

%%
%% The "title" command
\title{Let's Get Them All: Towards More Inclusive Marketing of Software Engineering Education}

%%
%% The "author" command and its associated commands are used to define
%% the authors and their affiliations.
\author{Sonja Hyrynsalmi}[%
orcid= 0000-0002-1715-6250,
email=sonja.hyrynsalmi@lut.fi
]
\address{LUT University, Lahti Campus, Finland}

\author{Aino Heimonen}[%
orcid= 0009-0006-0030-3783,
email=ainohei08@gmail.com
]
\address{University of Oulu, Oulu, Finland}

\author{Ella Peltonen}[%
orcid= 0000-0002-3374-671X,
email=ella.peltonen@oulu.fi
]
\address{University of Oulu, Oulu, Finland}

%%
%% The abstract is a short summary of the work to be presented in the
%% article.
\begin{abstract}
To increase the representation of women and other underrepresented groups in the software industry, attention should be paid to how these groups are recruited into relevant higher education programmes. Modern student recruitment marketing aims to create a multifaceted yet realistic picture of the field and to reach more diverse target groups. We seek to understand how SE study programmes in Finland utilise different inclusive marketing strategies alongside the official university branding and student recruitment. With regard to diversity, the results particularly emphasised equality, accessibility, and flexible study pathways that take into account students’ different backgrounds. Participants viewed the development and promotion of diversity marketing as important for increasing the field’s appeal and accessibility. The results show how marketing run by software engineering programme staff and faculty members complements official student recruitment through multiple channels, including social media and more personal marketing activities.
\end{abstract}

%%
%% Keywords. The author(s) should pick words that accurately describe
%% the work being presented. Separate the keywords with commas.

%%
%% This command processes the author and affiliation and title
%% information and builds the first part of the formatted document.
\maketitle

\section{Introduction}

Diversity in the software engineering industry has been described as being in crisis~\cite{albusays2021diversity}. Many SE higher-education programmes have already concentrated on student recruitment diversity, especially targeting potential female candidates \cite{hyrynsalmi2024second}. Despite the efforts, women remain underrepresented in both SE education and industry~\cite{hill2010so}. At the same time, generative AI and changes in the labour market may affect students’ interest in SE careers. For example, recent US data shows declining undergraduate computing enrolment, with growing concerns about the labour market and AI as possible reasons~\cite{george2025cerp}. 

Universities use several student marketing strategies~\cite{camilleri2020higher} and branding activities~\cite{beneke2011marketing,rauschnabel2016brand}. Physical recruitment, such as on-campus events and study fairs, is often reported as an efficient means of marketing to applicants, alongside university websites and brochures~\cite{constantinides2011potential} and online content created by students~\cite{sandlin2014building}. In addition, universities also use social media content, specific pages, or targeted ads for marketing and recruitment ~\cite{constantinides2011potential, assimakopoulos2017effective}. Common to these activities is that they are often run at the university level by marketing professionals rather than by targeting study programmes, although some active staff members can also do some 'unofficial marketing' by themselves.

However, less is known about the marketing conducted by individual SE programmes and staff members, and how it supports diversity and inclusion in SE student recruitment, an important part of the future software talent pipeline. In this paper, we focus on marketing and inclusivity as seen by SE programme directors and other faculty members included in marketing planning. The results are drawn from interviews in five universities in Finland. In particular, we investigate developments in this "unofficial" marketing and how it coexists with official student recruitment strategies, the metrics used, and the target groups, and explore how diversity is reflected in the programmes and their future development.
\section{Method and Research Process}

This qualitative study complements our earlier research on students’ pathways into software engineering education~\cite{hyrynsalmi2024second} by examining programme representatives’ views on marketing and inclusivity.
The data consist of five semi-structured video interviews conducted in Finland during the academic year 2023-2024. The participants gave their informed consent for video recording and use of data for research purposes. Six participants from five universities were interviewed, including bachelor's or master's programme directors and coordinators, as well as a staff member involved in planning the department's marketing activities. One interview included two participants. The interviews lasted 41–52 minutes and were conducted in Finnish. The interview themes were around the programme's marketing, target groups, marketing channels and metrics, as well as diversity and inclusion in recruitment and education. One aim was also to collect best practices to share among Finnish universities.

The interviews were transcribed and analysed using thematic analysis following the principles of Braun and Clarke\cite{braun2006using}. Following familiarisation with the data, relevant passages were coded, and the codes were grouped into broader themes concerning marketing practices, inclusivity, and programme development. The findings presented in this paper describe participants’ experiences and perceptions rather than the measured effectiveness of individual marketing or educational interventions.

%\section{Results}

%The results are divided into two sections: the first deals with the marketing of programmes, and the second focuses directly on diversity. The first part focuses on metrics for measuring marketing performance, their validity, how marketing has changed over the last decade, and how various social media channels have emerged alongside traditional marketing channels. Furthermore, we examine how and why the sector's marketing reach has expanded and how the importance of the university brand in marketing has grown. Figure \ref{fig:marketing} illustrates the key concepts. The diversity of studies, in turn, focuses on themes related to diversity within the SE programmes in Finland, such as the potential future development of diversity in the field and various pathways to entry into SE. The aim is to explore themes of diversity in SE studies and their implementation, both currently and in the future. The key inclusivity aspects are illustrated in Figure \ref{fig:inclusivity}.

\section{Many Faces of Marketing Strategies}

\begin{figure}
    \centering
    \includegraphics[width=0.9\linewidth,trim={0 0 0 2cm},clip]{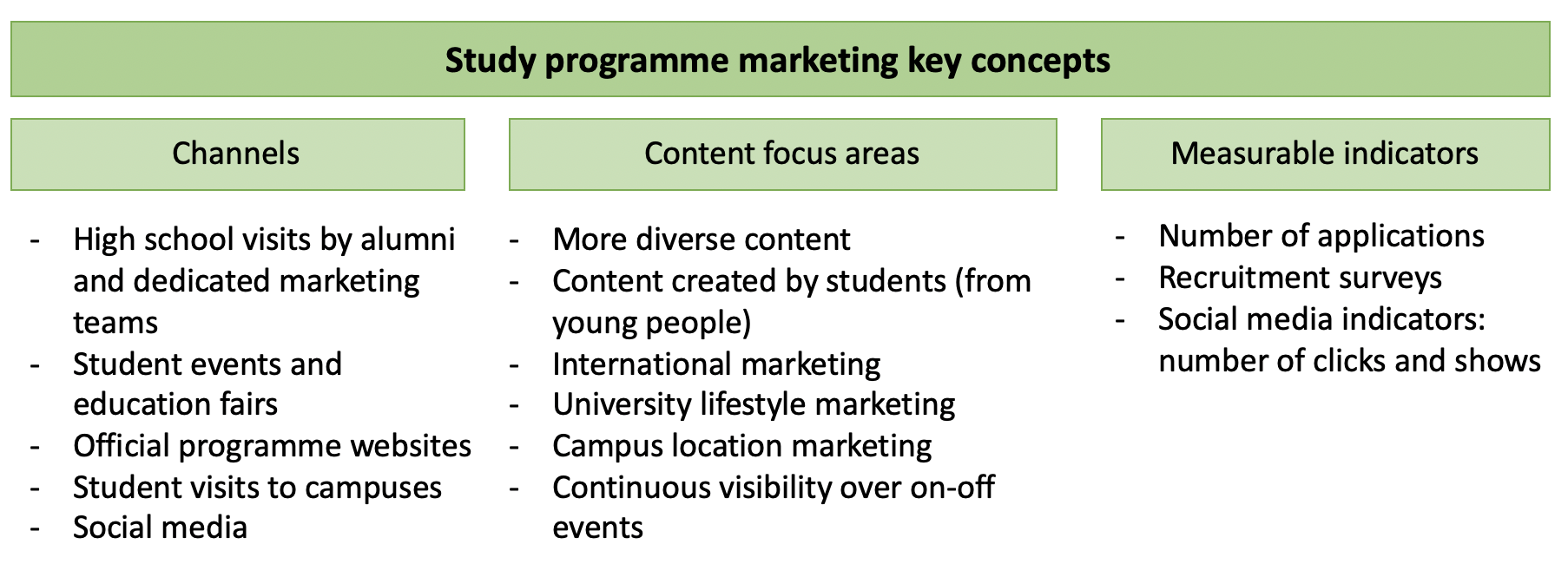}
    \caption{Study programme marketing key concepts based on the interviews of the degree programme leads.}
    \label{fig:marketing}
\end{figure}

First, we examine how the marketing of SE programmes has changed and how programmes seek to reach prospective students. Figure \ref{fig:marketing} summarises the key concepts delivered from the interview material. The aim of marketing SE programmes is to raise awareness of the field by building a diverse yet realistic image of it. Participants highlighted that social media has most changed student recruitment marketing. The social media channels mentioned in the interviews included Facebook, Instagram, TikTok, and YouTube. Alongside social media, traditional channels were seen as important. They include, e.g., Opintopolku, an official website maintained by the Finnish National Agency for Education, as well as school visits, alumni, study fairs, and events. 

The content of marketing has also become more diverse. Participants described using student-created content to present studies and student life from the perspective of younger people. They also highlighted posts about the university campus, location, and events as examples of how continuous visibility is more important than individual marketing campaigns. Location was even seen as one of the key drivers in choosing a university; the city's reputation seems to influence the university’s reputation. Furthermore, although international marketing was not the focus of this research at this phase, many respondents noted that it was a separate, more demanding content focus area than national student recruitment.  

However, SE is still associated with many gendered preconceptions, and the sector remains male-dominated. Participants agreed that there was a need to attract people from different backgrounds, and especially women. They also discussed the visibility and acknowledgement of different study and career paths. One example highlighted as a best practice was DEFA (Digital Education For All), a collaboration among five Finnish universities that offers free first-year computer science modules to everyone \cite{pirttinen2022digital}. The second example shared was the "Flexibly Applying Software Skills to Working Life", which is a training pilot jointly implemented by Tampere University and the Seinäjoki University Centre \footnote{\url{https://www.tuni.fi/en/tau/research/software-expertise-flexibly-working-life-educational-pilot-south-ostrobothnia}}. These initiatives were noted as examples of flexible routes into software engineering education.

%The latest trend mentioned is international marketing, and many Finnish universities offer English-taught SE programmes at both the bachelor's and master's levels. However, various social factors, such as a lack of support networks and cultural differences, may prevent people from coming to Finland. The student target group has had to be expanded due to growing competition among universities, as SE and similar fields can be studied at almost every university in Finland. 

The indicators used to assess marketing included the number of applications, recruitment surveys (after graduation), and social media metrics such as views and clicks. However, participants highlighted that these indicators did not always show which marketing activities had influenced applications or whether the intended groups had been reached.

\section{Diversity: From Lived Reality to Recruitment Strategy}

\begin{figure}
    \centering
    \includegraphics[width=0.9\linewidth,trim={0 0 0 2cm},clip]{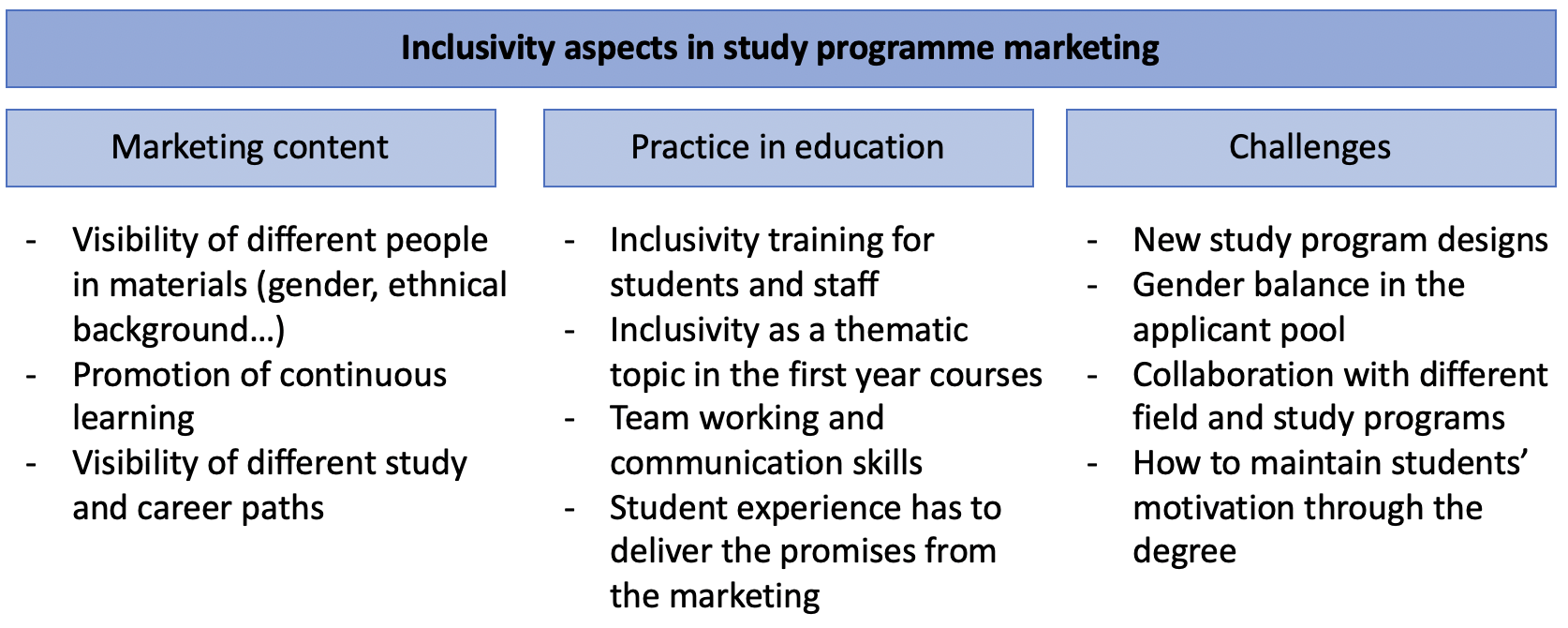}
    \caption{The key inclusivity aspects of SE study marketing and studies, most commonly mentioned by the programme directors in the interview data.}
    \label{fig:inclusivity}
\end{figure}

The key aspects of inclusivity reported in the interviews are illustrated in Figure \ref{fig:inclusivity}. In marketing, inclusivity was associated with the visibility of people from diverse backgrounds, the promotion of continuous learning, and the presentation of varied study and career paths. Participants emphasised that the programme and the student experience should match the inclusive image presented in marketing. They described the aim as building an inclusive and accessible learning environment in which every student can feel they belong, regardless of their background, characteristics or life circumstances. 

In SE programmes, the curricula are often based on the internationally recognised recommendations of the ACM and IEEE, which are adapted to suit each university. However, some participants noted that diversity and inclusion were not always explicitly included in curricula. Participants also highlighted the importance of educating students and lecturers about inappropriate behaviour and how to address it. Examples included active monitoring, training, study guidance, and tutoring. Furthermore, offering a range of introductory courses and, where possible, incorporating themes of inclusivity into course content can serve as preventive measures.

%In addition to teachers, students are responsible for active monitoring and have a duty to report inappropriate behaviour to staff. It is recommended that universities, particularly among teaching staff, engage in regular discussions on diversity issues and take students’ feedback into account, as students are often more aware of these issues than lecturers. 
%Representatives of the SE sector are often seen as role models; e.g., visible women in the sector can increase other women’s interest in it. 

%To broaden representation in the sector, alongside marketing, various entry routes are needed to complement traditional qualification-based selection and entrance examinations. Today, the importance of continuous learning is increasingly emphasised. Many people are more interested in developing their expertise and learning new skills than simply obtaining a qualification. From a diversity perspective, it is important to offer flexible study pathways and training opportunities to students in different life situations, thereby lowering the barrier to entry into the sector and enabling them to continue developing their skills in the future \cite{hyrynsalmi2024second}.

The gender balance of the applicant pool remained a key challenge. Participants also discussed how to maintain students’ motivation and support their progress throughout the degree. Some participants suggested that new interdisciplinary university programmes in SE could increase the representativeness and, in turn, its diversity by attracting students from diverse backgrounds and offering multiple pathways into the sector. Collaboration across disciplines was also seen as a way to recognise a wider range of skills and challenge gendered preconceptions. 

In addition to technical skills, participants highlighted that teamwork and communication skills are emphasised in both the curriculum and in working life. Several participants described team-building activities at the beginning of studies as a way to develop teamwork skills and help students form social networks.
\section{Discussions and Conclusions}

Based on the results, the key objective of marketing SE programmes is to raise awareness of the field and to paint as diverse yet realistic a picture of it as possible. Participants described marketing as no longer focusing solely on presenting study programmes but increasingly on shaping perceptions and crafting relatable narratives. The importance of social media has grown considerably over the last decade. However, it remains difficult for programme staff to know whether social media reaches the intended audiences. Therefore, traditional marketing channels remain an important part of universities’ marketing efforts alongside social media. The findings highlight the importance of diversity both in marketing and within the degree programmes themselves. The male-dominated nature of the SE sector and gendered preconceptions remain major challenges. Participants described efforts to broaden representation through flexible study pathways and educational opportunities. For the software sector, inclusive student recruitment matters because it shapes the diversity of the future workforce. As generative AI changes software work, future studies should examine how it affects the attractiveness of SE education to different groups. 

%With regard to diversity, universities are working to create inclusive and accessible learning environments for students through various means. Key measures include promoting equality, preventing inappropriate behaviour and intervening where necessary, supporting students through a range of activities, and offering flexible study pathways.

%%
%% The acknowledgments section is defined using the "acknowledgments" environment
%% (and NOT an unnumbered section). This ensures the proper
%% identification of the section in the article metadata, and the
%% consistent spelling of the heading.
%\begin{acknowledgments}
  
%\end{acknowledgments}

%% The declaration on generative AI comes in effect
%% in Janary 2025. See also
%% https://ceur-ws.org/GenAI/Policy.html
\section*{Declaration on Generative AI}
DeepL Translator was used for translating materials from Finnish to English. Grammarly was used for grammar and spelling checks. All content was reviewed and finalised by the author(s).

%%
%% Define the bibliography file to be used
\bibliography{refs,software}

@article{braun2006using,
  title={Using thematic analysis in psychology},
  author={Braun, Virginia and Clarke, Victoria},
  journal={Qualitative research in psychology},
  volume={3},
  number={2},
  pages={77--101},
  year={2006},
  publisher={Taylor \& Francis}
}

@article{george2025cerp,
  author  = {George, Kari},
  title   = {{CERP} Pulse Survey: A Snapshot of 2025 Undergraduate Computing Enrollment Patterns},
  journal = {Computing Research News},
  year    = {2025},
  volume  = {37},
  number  = {9},
  url     = {https://cra.org/crn/2025/10/cerp-pulse-survey-a-snapshot-of-2025-undergraduate-computing-enrollment-patterns/}
}

@inproceedings{hyrynsalmi2024second,
  title={The second round: Diverse paths towards software engineering},
  author={Hyrynsalmi, Sonja M and Peltonen, Ella and Vainionp{\"a}{\"a}, Fanny and Hyrynsalmi, Sami},
  booktitle={Proceedings of the 5th ACM/IEEE Workshop on Gender Equality, Diversity, and Inclusion in Software Engineering},
  pages={29--36},
  year={2024}
}

@inproceedings{pirttinen2022digital,
  title={Digital Education For All: Multi-University Study of Increasing Competent Student Admissions at Scale},
  author={Pirttinen, Nea and Leinonen, Juho and Auvinen, Annemari and Lappalainen, Vesa and Tynkkynen, Katja and Hedberg, Henrik and Laakso, Mikko-Jussi and Lemstr{\"o}m, Kjell},
  booktitle={ACM Conf on Learning@ Scale},
  pages={72--81},
  year={2022}
}

@article{albusays2021diversity,
  title={The diversity crisis in software development},
  author={Albusays, Khaled and Bjorn, Pernille and Dabbish, Laura and Ford, Denae and Murphy-Hill, Emerson and Serebrenik, Alexander and Storey, Margaret-Anne},
  journal={IEEE Software},
  volume={38},
  number={2},
  pages={19--25},
  year={2021},
  publisher={IEEE}
}

@book{hill2010so,
  title={Why so few? Women in science, technology, engineering, and mathematics.},
  author={Hill, Catherine and Corbett, Christianne and St Rose, Andresse},
  year={2010},
  publisher={ERIC}
}

@incollection{camilleri2020higher,
  title={Higher education marketing communications in the digital era},
  author={Camilleri, Mark},
  booktitle={Strategic marketing of Higher education in Africa},
  pages={77--95},
  year={2020},
  publisher={Routledge}
}

@article{beneke2011marketing,
  title={Marketing the institution to prospective students-A review of brand (reputation) management in higher education},
  author={Beneke, JH},
  journal={Int. journal of Business and Management},
  volume={6},
  number={1},
  pages={29},
  year={2011},
  publisher={Citeseer}
}

@article{rauschnabel2016brand,
  title={Brand management in higher education: the university brand personality scale},
  author={Rauschnabel, Philipp A and Krey, Nina and Babin, Barry J and Ivens, Bjoern S},
  journal={Journal of Business Research},
  volume={69},
  number={8},
  pages={3077--3086},
  year={2016},
  publisher={Elsevier}
}

@article{constantinides2011potential,
  title={Potential of the social media as instruments of higher education marketing: A segmentation study},
  author={Constantinides, Efthymios and Zinck Stagno, Marc C},
  journal={J of marketing for higher education},
  volume={21},
  number={1},
  pages={7--24},
  year={2011},
  publisher={Taylor \& Francis}
}

@article{assimakopoulos2017effective,
  title={Effective social media marketing strategy: Facebook as an opportunity for universities},
  author={Assimakopoulos, Costas and Antoniadis, Ioannis and Kayas, Oliver G and Dvizac, Dragana},
  journal={Int. J of Retail \& Distribution Management},
  volume={45},
  number={5},
  year={2017},
  publisher={Emerald Publishing Limited}
}

@article{sandlin2014building,
  title={Building authenticity in social media tools to recruit postsecondary students},
  author={Sandlin, Jean Kelso and Pe{\~n}a, Edlyn Vallejo},
  journal={Innovative Higher Education},
  volume={39},
  pages={333--346},
  year={2014},
  publisher={Springer}
}

\end{document}